\documentclass[aip,cha,reprint,amsmath,amssymb,groupedaddress,longbibliography]{revtex4-2}
\usepackage{graphicx}
\usepackage{bm}
\usepackage{mathtools}
\usepackage{booktabs}
\usepackage{hyperref}
\hypersetup{colorlinks=true,linkcolor=blue,citecolor=blue,urlcolor=blue}

\newcommand{\dd}{\mathrm{d}}
\newcommand{\wrap}{\operatorname{wrap}}

\begin{document}
\title{Collective dynamics of cardiomyocytes as a mechanically coupled oscillator ring}
\author{Akinari Tomiie}
\author{Nariya Uchida}
\affiliation{Department of Physics, Tohoku University, Sendai 980-8578, Japan}
\date{\today}

\begin{abstract}
We study the collective dynamics of mechanically motivated phase oscillators on a ring with inverse-cubic coupling. The phase lag of the coupling function depends on the nonlinearity of the individual cardiomyocyte oscillators. Simulations from random initial phases reveal $q$-twisted states, traveling defects, and irregular states. 
Increasing the nonlinearity from weak to moderate values accelerates the development of local phase alignment.
At moderate nonlinearity, higher harmonics favor global in-phase synchronization while leaving the late-time fractions of the three state classes largely unchanged. To describe the propagation of existing defects, we derive a finite-amplitude velocity formula from a nonlinear conservation law for a general periodic coupling function. Unlike the linear theory, which often predicts the wrong propagation direction, the finite-amplitude theory predicts the numerical velocities with a mean relative error below $1\%$ in both the first-harmonic model and the model retaining harmonics through order five. This accuracy, even for sharply varying phase gradients, is partly explained by the exact cancellation of nearest-neighbor flux errors in the spatial sum.

\end{abstract}
\maketitle

\begin{quotation}
\noindent\textbf{Mechanical interactions between beating heart cells can help organize their collective motion. In a ring of coupled oscillators, weaker nonlinear oscillations can lead to much slower development of local phase order. Nonuniform phase-difference patterns can also travel along the ring for long times. We show that a theory valid for small perturbations can predict the wrong direction of their motion. Taking the finite amplitude of the disturbance into account resolves this discrepancy, even when the coupling function is not sinusoidal or the phase differences vary sharply from site to site.}
\end{quotation}

\section{Introduction}\label{sec:introduction}

Coordinated contraction of cardiomyocytes enables the heart to pump blood. In mature cardiac tissue, this coordination is primarily attributed to electrical excitation and intracellular calcium signaling \cite{Bers2002,haraguchi2006}. Experiments have also demonstrated mechanical interactions through a shared elastic substrate \cite{Tang2011,Nitsan2016}. Cohen and Safran modeled cardiomyocytes as oscillating force dipoles and predicted orientation-dependent in-phase or antiphase synchronization from an energetic analysis \cite{CohenSafran2016}. Related studies examined nonlinear restoring forces in viscoelastically coupled oscillators \cite{SteinLutherParlitz2017} and stiffness-dependent synchronization in chains of model cardiomyocytes \cite{SpreckelsenLutherParlitz2019}. A dynamical two-cell model further showed by phase reduction that the far-field interaction strength decreases approximately as the inverse cube of separation, whereas the phase lag depends predominantly on cell orientation and oscillator nonlinearity \cite{TomiieUchida2026}. Experiments also suggest a role for mechanical interactions at the tissue level \cite{Horning2012}. A recent ring model incorporating mechano-electric feedback showed that state-dependent elastic coupling can extend the spatial correlation length \cite{Morimura2026}.

\begin{figure}[t]
\centering
\includegraphics[width=\linewidth]{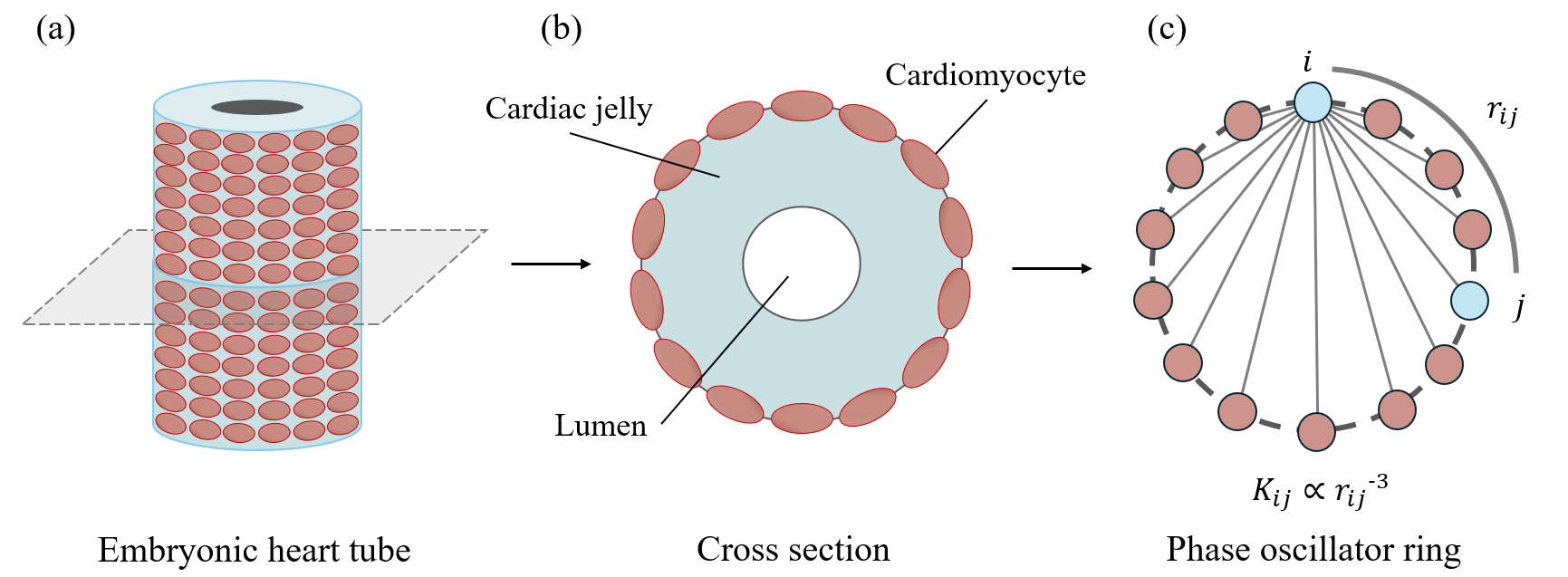}
\caption{
Model geometry. (a) Embryonic heart tube, with the dashed plane indicating the cross section in (b). (b) Cross section showing the cardiomyocytes, cardiac jelly, and lumen. (c) One-dimensional ring of phase oscillators representing the circumferential arrangement of cardiomyocytes. The coupling is $K_{ij}=K_0/r_{ij}^3$, with $r_{ij}$ the shortest periodic distance in units of the lattice spacing.
}
\label{fig:model}
\label{fig:heart_ring}
\end{figure}

We focus on the early embryonic heart, where beating persists even when electrical coupling through gap junctions is blocked, suggesting a role for mechanical signaling \cite{Chiou2016}. In chick embryos, the primitive heart tube begins beating around Hamburger--Hamilton (HH) stages 10--11 \cite{Martinsen2005}. At these stages, myocardial and endocardial layers are separated by a thick, gel-like extracellular matrix called the cardiac jelly \cite{Nerurkar2006,MannerYelbuz2019,Shi2014,Filas2011}. This structure motivates an idealized one-dimensional ring of circumferentially oriented cardiomyocytes [Fig.~\ref{fig:heart_ring}].

Nonlocally coupled phase oscillators exhibit rich
collective dynamics, including twisted states,
chimera states, and long-lived transients
\cite{WolfrumOmelchenko2011}.
The stability of twisted states has been studied
in oscillator rings with power-law interactions
\cite{LeeKimPark2024}.
In systems with finite-range coupling, traveling defects
emerge during the transition from coherent to incoherent
dynamics and can lead to spatiotemporal intermittency
\cite{Duguet2019,KawaseUchida2019}.
Their statistical properties, including propagation speed and spatial extent, have recently been investigated in relation to the onset of chimera states \cite{Zhou2026}. Nonlinear traveling waves have also been studied in dispersively coupled oscillator chains \cite{AhnertPikovsky2008,RosenauPikovsky2020}. Here we seek to predict finite-amplitude defect velocities from the observed phase profiles, without assuming a particular traveling-wave shape.

Here we relate the collective-state selection of a finite ring with inverse-cubic coupling to the nonlinear oscillatory dynamics of individual cardiomyocytes. We distinguish local phase alignment from global in-phase synchronization and compare the sinusoidal model with a higher-harmonic model. We then derive a finite-amplitude velocity formula for traveling defects with general shapes and explain its accuracy even for sharply varying phase differences.

\section{Model and collective dynamical states}\label{sec:model}

In our previous study \cite{TomiieUchida2026},
we modeled a cardiomyocyte as a self-sustained
force-dipole oscillator governed by the dimensionless
Rayleigh equation,
\begin{equation}\label{eq:rayleigh}
 \ddot{X}_i-\mu(1-\dot{X}_i^2)\dot{X}_i+X_i
 =-F_i^{\mathrm{el}},
\end{equation}
where $X_i$ is the cell extension, $\mu$ controls the nonlinear oscillation dynamics, and $F_i^{\mathrm{el}}$ is the elastic force. For two cells on a semi-infinite elastic substrate, the force is obtained from the elastic Green's function and the phase coupling function $\Gamma(\Delta\phi)$ by weak-coupling phase reduction (Sec.~S1).

Retaining the first harmonic of the phase coupling function gives
\begin{equation}\label{eq:phase_coupling}
 \Gamma(\Delta\phi)
 \simeq A+K\sin(\Delta\phi+\alpha),
\end{equation}
where $A$ is a constant, $K\geq0$ is the coupling
amplitude, and $\alpha$ is the phase lag.
The phase lag depends not only on the relative
orientation of the cells but also on the nonlinear
properties of the individual oscillators.

\begin{figure}[t!]
\centering
\includegraphics[width=\linewidth]{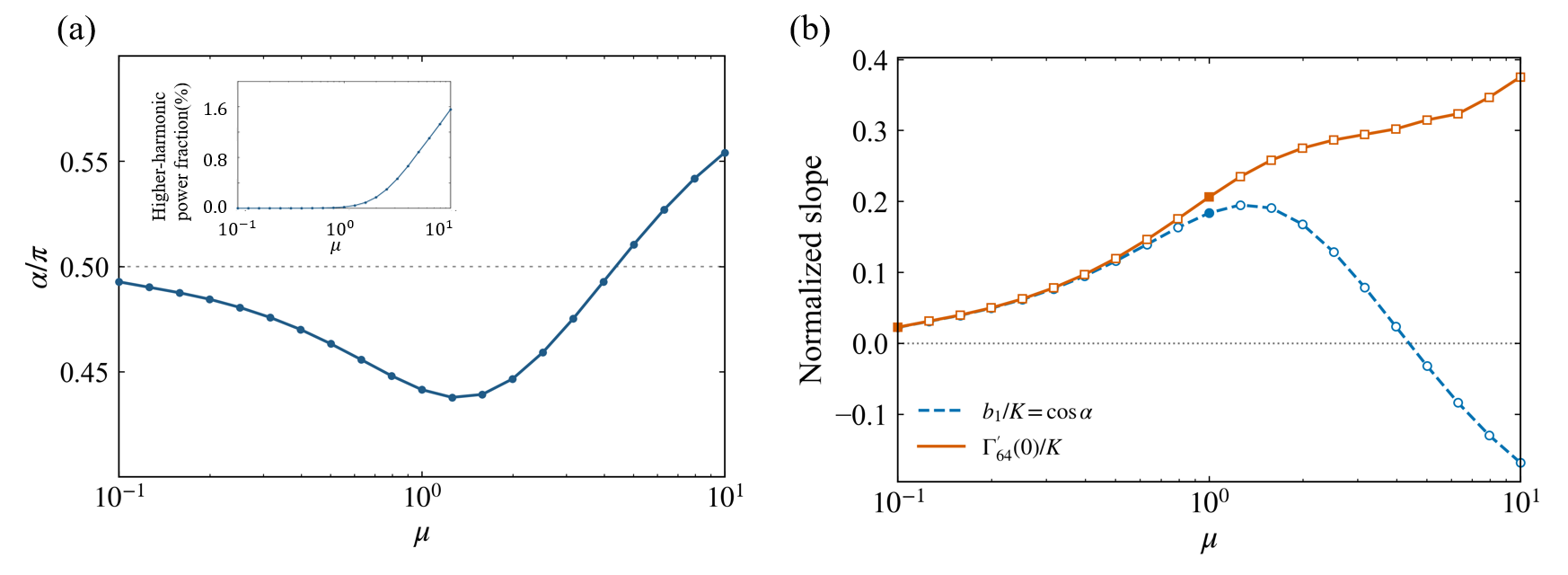}
\caption{
Dependence of the phase coupling on the Rayleigh
nonlinearity parameter $\mu$ for two cardiomyocytes
aligned end-to-end along their contraction axes.
(a) Phase lag $\alpha/\pi$ obtained by fitting the
phase coupling function to
$\Gamma(\Delta\phi)\simeq A+K\sin(\Delta\phi+\alpha)$.
The horizontal dashed line indicates $\alpha=\pi/2$.
Inset: Fraction of Fourier power contained in higher
harmonics, excluding the constant component, expressed
as a percentage.
(b) Normalized slope at in-phase locking from the first
harmonic, $b_1/K=\cos\alpha$, and from the Fourier
representation truncated at the 64th harmonic,
$\Gamma_{64}'(0)/K$. The horizontal dashed line indicates
zero slope. Filled markers at $\mu=0.1$ and $1$ identify
the endpoints of the phase-lag interval explored in the ring simulations.
}
\label{fig:lag}
\end{figure}

The phase lag varies nonmonotonically with $\mu$ and exceeds $\pi/2$ at large $\mu$ [Fig.~\ref{fig:lag}(a)]. Although higher harmonics account for less than 1.6\% of the nonconstant Fourier power, the slope from the first harmonic and that from the order-64 Fourier representation can have opposite signs [Fig.~\ref{fig:lag}(b)]. The fitted lag alone thus does not determine the linear stability of pairwise in-phase locking at large $\mu$.

We focus on $0.1\leq\mu\leq1$, where the difference in the slopes is relatively small. At both endpoints the stable winding-number ranges for $N=60$ coincide for the first-harmonic and order-64 truncations (Sec.~S1), assuming the same spatial dependence for all harmonics. Motivated by these checks, we use the first-harmonic approximation as a reference model and test the nonlinear dynamics with higher harmonics at $\mu=1$, where their contribution is larger than at $\mu=0.1$.

Based on these results, we consider an idealized one-dimensional ring of $N$ identical oscillators representing cardiomyocytes around the embryonic heart tube (Fig.~\ref{fig:model}). Retaining the first harmonic and inverse-cubic distance dependence gives a spatially extended Sakaguchi--Kuramoto model \cite{SakaguchiKuramoto1986},
\begin{equation}\label{eq:model}
 \dot{\phi}_i=\omega_0+\sum_{j\ne i}K_{ij}\sin(\phi_j-\phi_i+\alpha),
 \qquad K_{ij}=\frac{K_0}{r_{ij}^3},
\end{equation}
where $i,j=0,\ldots,N-1$, $K_0$ is the nearest-neighbor coupling strength, and $r_{ij}=\min(|i-j|,N-|i-j|)$ is the shortest distance in lattice units. The sum extends over all other oscillators, and the constant coupling component is absorbed into $\omega_0$. A geometric estimate motivates a representative size $N=60$ (Sec.~S1). We assume pairwise additive interactions and extend the far-field inverse-cubic law to all separations, including nearest neighbors. The parameter $K_0$ is independent and sets the time scale; it is not identified with a near-field coupling derived from the two-cell problem. This is a phenomenological ring model, not a calculation of the elastic response of a curved, multilayered myocardium.

For the higher-harmonic comparison we replace the sine in Eq.~\eqref{eq:model} with the normalized coupling function
\[
 g_H(\psi)=\sum_{n=1}^{H}
 \big[c_n\cos(n\psi)+s_n\sin(n\psi)\big],
\]
where $c_n=a_n/K$ and $s_n=b_n/K$ are the normalized Fourier coefficients (Sec.~S1). The first-harmonic model (H1) has $c_1=\sin\alpha$ and $s_1=\cos\alpha$. In the model H5 we retain harmonics $1$--$5$, assuming the same spatial kernel for all harmonics. Both models use the same first harmonic at $\mu=1$ ($\alpha/\pi\simeq0.441253$).

\begin{figure*}[t]
\centering
\includegraphics[width=\linewidth]{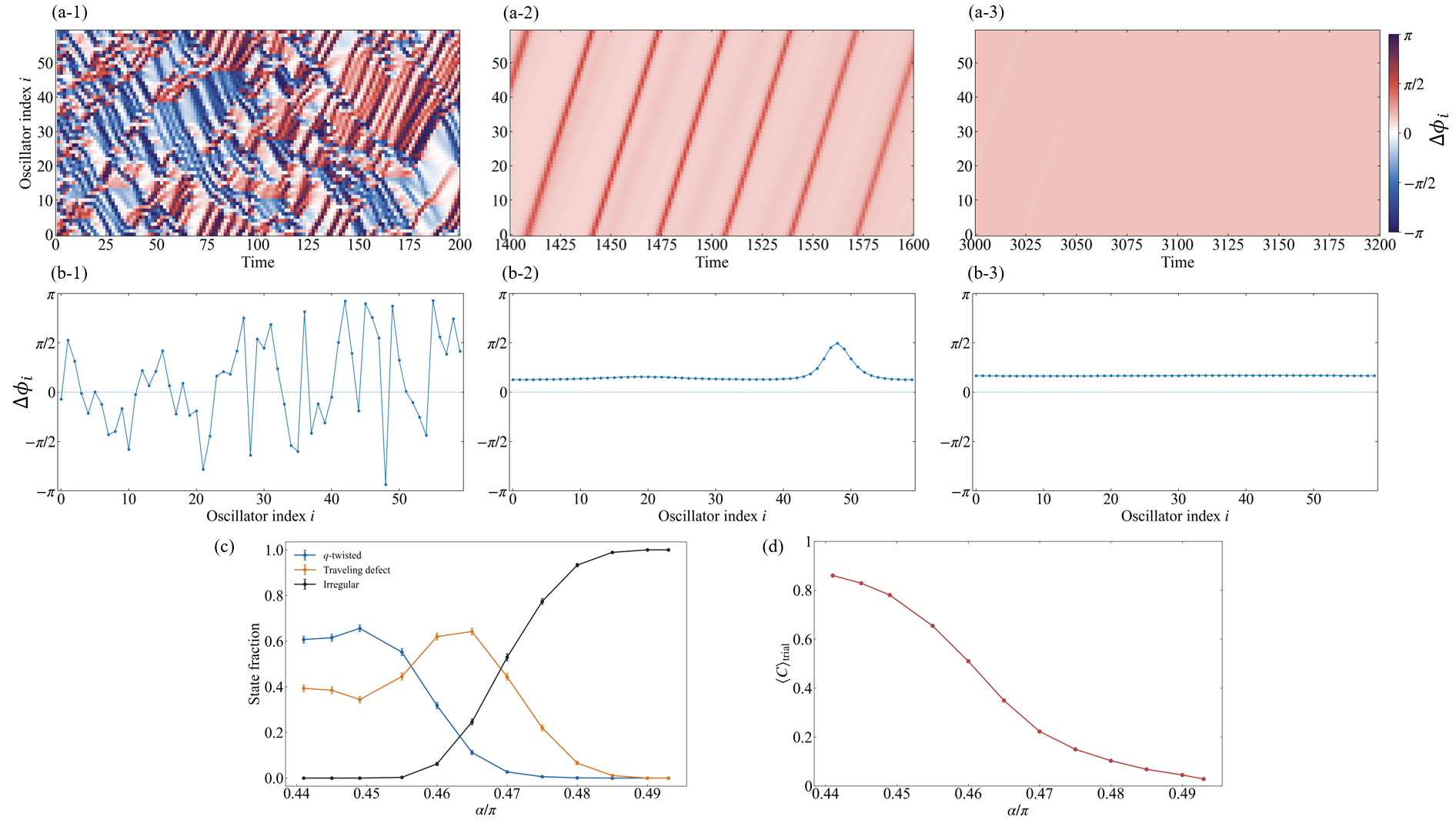}
\caption{
Collective dynamics in H1 for $N=60$ and $K_0=1$.
(a-1)--(a-3) Spatiotemporal patterns of nearest-neighbor phase
differences $\Delta\phi_i$ for $\mu=1$ ($\alpha=0.441\pi$),
showing an irregular state, a traveling defect, and a
$q$-twisted state, respectively, during a single trial.
(b-1)--(b-3) Corresponding spatial profiles at $t=100.5$,
1500, and 3100.5, respectively.
(c) Fractions of $q$-twisted states (blue), traveling defects
(orange), and irregular states (black) at $t=80000$
as functions of $\alpha/\pi$.
(d) Trial-averaged nearest-neighbor phase correlation
$\langle C\rangle_{\mathrm{trial}}$ at the same observation time.
Each point in (c) and (d) is obtained from $10^3$ trials
with random initial phases.
Error bars in (c) and (d) indicate one standard error of
the estimated fractions and mean correlation, respectively.
}
\label{fig:states}
\end{figure*}

To isolate the effect of the phase lag, we vary $\alpha/\pi$ over 12 values between 0.441 and 0.493, corresponding at the endpoints to $\mu=1$ and $0.1$, respectively. We fix $K_0=1$ and set $\omega_0=0$ in a rotating frame. Thus, within H1 at fixed $K_0$, $\mu$ enters only through $\alpha$. For each phase lag, $10^3$ trials with the same set of initial configurations (independent uniform phases on $[0,2\pi)$) are integrated to $t=80000$ using fourth-order Runge--Kutta with time step 0.05 (Sec.~S2).
We define the nearest-neighbor phase difference $\Delta\phi_i=\wrap(\phi_{i+1}-\phi_i)$, with $\wrap(x)=(x+\pi)\bmod 2\pi-\pi$, and the winding number
\begin{equation}
 q=\operatorname{round}(\sum_i\Delta\phi_i/2\pi).
\end{equation}

For $\mu=1$, numerical simulations reveal three types of
collective states: irregular states, traveling defects,
and $q$-twisted states.
Representative examples are shown in
Figs.~\ref{fig:states}(a-1)--(a-3) and
\ref{fig:states}(b-1)--(b-3).
In the irregular state, defect-like structures
propagate along the ring, repeatedly appearing
and disappearing
[Figs.~\ref{fig:states}(a-1) and
\ref{fig:states}(b-1)].
In the traveling defect state, a nonuniform
phase-gradient profile propagates without
appreciable change in shape, typically on a
nearly uniform background
[Figs.~\ref{fig:states}(a-2) and
\ref{fig:states}(b-2)].
Finally, in the $q$-twisted state the phase
gradient is uniform and the oscillators rotate
with a common frequency [Figs.~\ref{fig:states}(a-3) and
\ref{fig:states}(b-3)]:
\begin{equation}\label{eq:qstate}
 \phi_i^{(q)}(t)=\Omega_qt+Qi+\phi_0,
 \qquad Q=\frac{2\pi q}{N}.
\end{equation}
We observe both transitions from irregular states
to twisted states and transitions via traveling
defects.
Some defects persist for long times before
disappearing.

We classify states using 11 snapshots spanning the preceding 37.5 time units. A $q$-twisted state has a nearly uniform gradient and constant winding over the final three snapshots. For other profiles we construct a periodic real-valued lift $\vartheta_i$ of the angular phase difference. Traveling defects require a reliable lift, constant lifted winding $\tilde q=\sum_i\vartheta_i/(2\pi)$, and mean RMS distance $D_{\mathrm{shape}}\leq1.0$ rad from the final profile after cyclic shifts and branch alignment. Other states are classified as irregular. The criteria measure shape persistence, not propagation itself, and allow multiple peaks (Sec.~S2).

Figure~\ref{fig:states}(c) shows how the state fractions
at $t=80000$ depend on $\alpha$.
At $\alpha=0.441\pi$, 60.7\% of the trials are classified
as $q$-twisted states and 39.3\% as traveling defects.
As $\alpha$ increases, the fraction of twisted states
initially increases slightly and then decreases markedly,
while the defect fraction reaches 64.2\% at
$\alpha=0.465\pi$, the largest value among the sampled
phase lags.
Irregular states become dominant closer to $\pi/2$,
and all trials at $\alpha/\pi=0.490$ and 0.493
are classified as irregular at the observation time.
These fractions characterize the collective dynamics
at a finite time rather than the asymptotic attractor
distribution.

To quantify local phase alignment independently of the
state classification, we define the mean nearest-neighbor
phase correlation
\begin{equation*}
 C(t)=\frac{1}{N}\sum_{i=0}^{N-1}
 \cos[\phi_{i+1}(t)-\phi_i(t)],
\end{equation*}
with periodic indices. For an ideal $q$-twisted state, $C=\cos(2\pi q/N)$. We average $C(80000)$ over all $10^3$ trials for each lag (Sec.~S2). As shown in Fig.~\ref{fig:states}(d), $\langle C\rangle_{\mathrm{trial}}$ decreases monotonically over the sampled lags, from 0.8603 at $\alpha=0.441\pi$ to 0.0284 at $\alpha=0.493\pi$, indicating weaker local phase alignment. A small $C$ alone does not imply irregular dynamics.

The differences in the state fractions may partly reflect slower relaxation near $\alpha=\pi/2$. The real parts of the linear eigenvalues about a given twisted state are proportional to $\cos\alpha$ (Sec.~\ref{sec:stability}). We therefore compare the dynamics at equal rescaled times $\tau=t\cos\alpha$. Even after this rescaling, the even component of the coupling retains a factor $\tan\alpha$ (Sec.~S3).

At $\alpha=0.441\pi$ and $t=9600$ ($\tau\simeq1769$), 49.7\% of the 1000 trials are twisted and 50.3\% are traveling defects, whereas all trials at $\alpha=0.493\pi$ and $t=80000$ ($\tau\simeq1759$) are irregular. The contrast suggests that the delay in collective ordering is not explained solely by the local linear relaxation factor $1/\cos\alpha$. Whether irregular dynamics persists asymptotically remains unresolved.

Thus, at fixed coupling amplitude, increasing the nonlinearity over the range studied promotes local phase alignment within a finite time. In separate paired simulations at $\mu=1$ (unrounded phase lag), we integrated H1 and H5 using the same 1000 random initial configurations. At $t=80000$, the respective fractions of twisted states are $58.2\%$ and $57.0\%$, with the remaining trials classified as traveling defects, whereas $\langle C\rangle_{\mathrm{trial}}$ increases from 0.8564 to 0.9254. The late-time state fractions are similar, although their earlier evolution differs (Sec.~S7 and Fig.~S5). This ensemble-level check does not imply agreement for individual trials or throughout the phase-lag interval.

AI assistance was used in developing numerical codes and analysis procedures for the higher-harmonic comparisons and extending the finite-amplitude velocity theory (see Sec. S7 of the supplementary material for details).

\section{Linear stability and propagation velocity}\label{sec:stability}

\begin{figure*}[t]
\centering
\includegraphics[width=\linewidth]{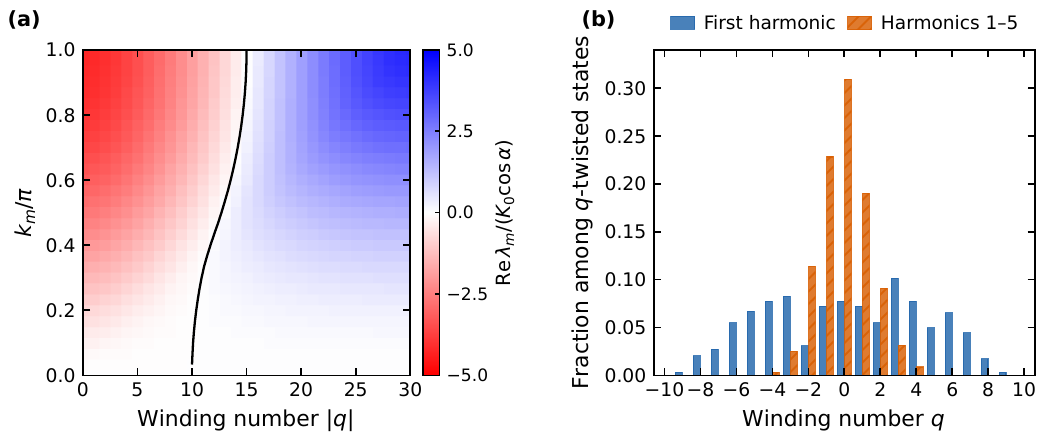}
\caption{
Linear stability analysis and winding-number selection for $N=60$ and $K_0=1$.
(a) Mode-resolved normalized growth rate
$\operatorname{Re}\lambda_m/(K_0\cos\alpha)$ in H1,
plotted against $|q|$ and $k_m/\pi$. The normalized rate is independent of $\alpha$ in H1.
The black curve marks the interpolated zero-growth boundary for
nonzero modes. Red (blue) corresponds to decaying (growing) modes
for the positive-$\cos\alpha$ regime considered here.
(b) Winding-number distributions among $q$-twisted states at $t=80000$ for $\mu=1$ in H1 (blue) and H5 (orange). The same 1000 random initial configurations are used in each model. The distributions are normalized separately by the numbers of twisted states (582 and 570, respectively).
}
\label{fig:collective_selection}
\end{figure*}

To determine the stability of a $q$-twisted state, we set $\phi_i=\phi_i^{(q)}+\eta_i$ in Eq.~\eqref{eq:model} and linearize with respect to $\eta_i$. The linearized equation is diagonal in the Fourier modes $\eta_i\propto\exp(\lambda_m t+\mathrm{i}k_m i)$, with $k_m=2\pi m/N$. The eigenvalues are
\begin{equation}\label{eq:lambda_exact}
 \lambda_m(Q)=K_0\sum_{r=1}^{N-1}\frac{\cos(Qr+\alpha)}{d_r^3}
 (e^{\mathrm{i}k_mr}-1),
\end{equation}
where $d_r=\min(r,N-r)$. The mode $m=0$ is neutral; stability requires $\operatorname{Re}\lambda_m<0$ for all other modes. Pairing $r$ and $N-r$ gives $\operatorname{Re}\lambda_m(Q;\alpha)=\cos\alpha\,\operatorname{Re}\lambda_m(Q;0)$. Figure~\ref{fig:collective_selection}(a) shows the normalized growth rate for $N=60$. In H1, all sampled phase lags have $\cos\alpha>0$ and hence the same stable range $|q|\leq9$. For $g_H$, the derivative $g_H'(Qr)$ replaces $\cos(Qr+\alpha)$ in Eq.~\eqref{eq:lambda_exact}; H5 has the same stable range at $\mu=1$. The stability boundary varies nonmonotonically with $N$ and approaches $|Q|=\pi/3$ in the long-wavelength, large-$N$ limit (Sec.~S3 and Fig.~S1).

Despite the same stable winding-number range, the distributions for H1 and H5 differ markedly [Fig.~\ref{fig:collective_selection}(b)]. H1 has a broad distribution with peaks away from zero (see also the larger H1 ensemble in Fig.~S2), whereas H5 is concentrated near $q=0$. The fraction of $q=0$ states among all trials increases from $4.5\%$ to $17.6\%$, and the mean $|q|$ among twisted states decreases from 3.66 to 1.05. Thus small higher harmonics can substantially affect nonlinear winding-number selection without changing the stable range. This is consistent with the larger nearest-neighbor correlation in H5. The distributions are finite-time statistics, not asymptotic basin volumes.

In H1 with symmetric coupling, the divergence of the phase-space flow is
\begin{equation}
 \nabla_{\boldsymbol{\phi}}\cdot\dot{\boldsymbol{\phi}}
 =-2\cos\alpha\sum_{i<j}K_{ij}\cos(\phi_j-\phi_i).
\end{equation}
At $\alpha=\pi/2$, the H1 flow preserves phase-space volume, precluding attraction to twisted states from a set of initial conditions of positive measure \cite{Pikovsky2026}. Proximity to this limit may contribute to long-lived irregular dynamics (Sec.~S3). Higher-harmonic sine terms can break this volume-preserving property.

The phase-lag dependence of winding-number selection in H1 is examined in Sec.~S4 and Fig.~S2.

The nearest-neighbor phase-difference perturbation obeys the same dispersion relation as the phase perturbation, with mode velocity $v_{\mathrm{ph}}=-\operatorname{Im}\lambda_m/k_m$. Taking the long-wavelength limit of the paired interactions at fixed $N$ gives (Sec.~S3)
\begin{equation}\label{eq:linear_velocity}
 v_{\mathrm{lin}}(Q)=2K_0\sum_{r=1}^{R}\sum_{n=1}^{H}
 \frac{nc_n\sin(nQr)}{r^2},
\end{equation}
where $R=\lfloor(N-1)/2\rfloor$. For H1 this reduces to $2K_0\sin\alpha\sum_{r=1}^{R}\sin(Qr)/r^2$.
This velocity describes broad, small-amplitude perturbations, but can even predict the wrong direction of propagation for finite-amplitude defects [Fig.~\ref{fig:defect_velocity}(a)].

\section{Finite-amplitude theory of defect propagation}\label{sec:defect_propagation}
\subsection{Nonlinear velocity prediction}\label{subsec:nonlinear_propagation}

To go beyond the linear approximation, we consider the dynamics of the phase gradient $\vartheta_i$ on a continuously chosen branch. For the general periodic coupling function $g_H$, the exact lattice conservation law, in the rotating frame, is
\begin{align}
 \mathcal{F}_i[\phi]&=-\sum_{j\ne i}K_{ij}g_H(\phi_j-\phi_i),\label{eq:discrete_flux}\\
 \dot\vartheta_i&=-(\mathcal{F}_{i+1}-\mathcal{F}_i).\label{eq:discrete_conservation}
\end{align}
For a uniform gradient $Q$, pairing the forward and backward interactions gives the local flux
\begin{equation}\label{eq:nonlinear_flux}
 \mathcal{F}(Q)=-2K_0\sum_{r=1}^{R}\sum_{n=1}^{H}
 \frac{c_n\cos(nQr)}{r^3}.
\end{equation}
Only the even part of $g_H$ contributes to this paired flux. We omit the weak antipodal term for even $N$ in the local prediction (but not in the numerical dynamics). The flux is the negative of the collective frequency relative to $\omega_0$ with the same omission, and $\mathcal{F}'(Q)=v_{\mathrm{lin}}(Q)$.

If $\vartheta_i$ varies slowly with $i$, the phase differences between oscillator $i$ and its neighbors can be approximated by those of a uniform gradient $\vartheta_i$. Neglecting the antipodal term and using the local approximation $\mathcal{F}_i[\phi]\simeq\mathcal{F}(\vartheta_i)$, Eq.~\eqref{eq:discrete_conservation} reduces to
\begin{equation}\label{eq:nonlinear_conservation}
 \partial_t\vartheta+\partial_x\mathcal{F}(\vartheta)\simeq0,
\end{equation}
where $x$ is measured in units of the lattice spacing. In contrast to the linear approximation, the local advection velocity $\mathcal{F}'(\vartheta)$ varies within a defect of finite amplitude.

Let $\vartheta(x,t)=Q+u(x,t)$, where $Q$ is a constant background gradient and $u$ is a localized profile. If the extent of the defect is small compared to $N$, we may regard the ring as an infinite line. The integral $\mathcal{M}=\int u\,\dd x$ is conserved under Eq.~\eqref{eq:nonlinear_conservation}. For $\mathcal{M}\ne0$ we define the centroid by $X_{\mathrm{CM}}=\mathcal{M}^{-1}\int xu\,\dd x$. Differentiating $X_{\mathrm{CM}}$ and integrating by parts gives
\begin{equation}\label{eq:centroid_velocity}
 v_{\mathrm{CM}}\simeq\frac{1}{\mathcal{M}}\int_{-\infty}^{\infty}
 [\mathcal{F}(Q+u)-\mathcal{F}(Q)]\,\dd x.
\end{equation}
The velocity is thus given by an average of the secant slope $[\mathcal{F}(Q+u)-\mathcal{F}(Q)]/u$ with weight $u/\mathcal{M}$.

\begin{figure*}[t]
\centering
\includegraphics[width=\linewidth]{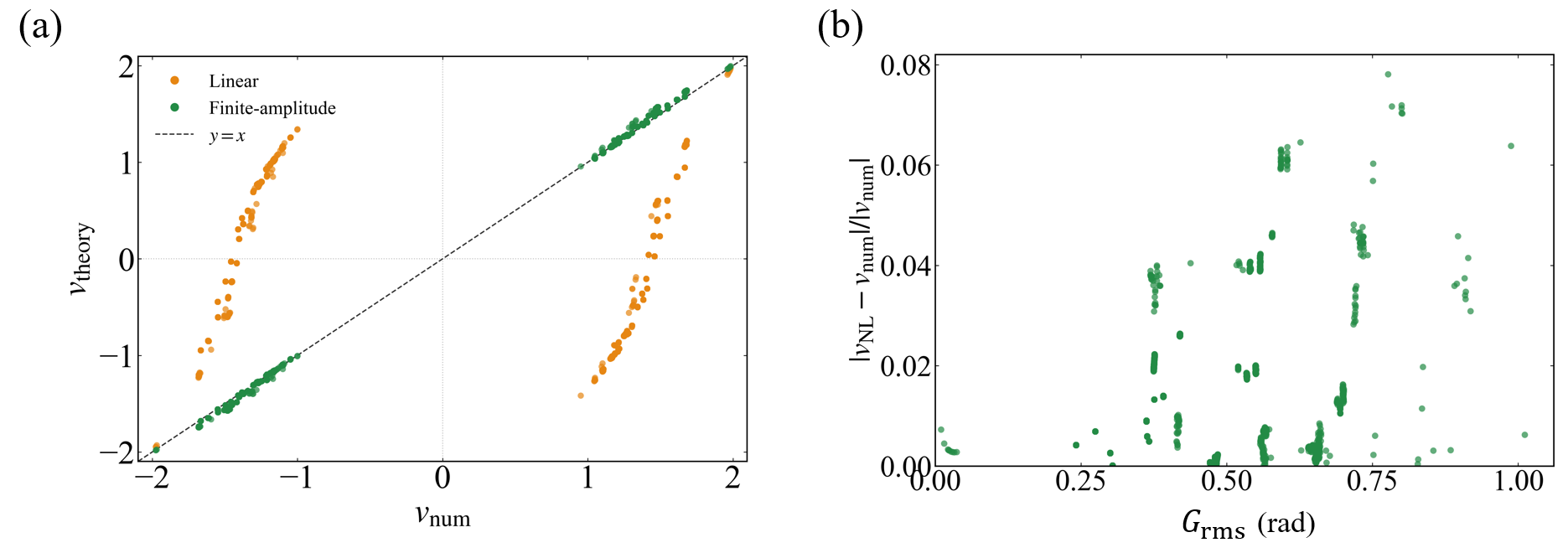}
\caption{
Propagation of traveling defects in H1 for $N=60$, $K_0=1$, and
$\alpha=0.441\pi$ ($\mu=1$). All 4016 defect states identified at
$t=80000$ among $10^4$ trials with random initial phases are included.
(a) Theoretical propagation velocities $v_{\mathrm{theory}}$ versus
numerically measured velocities $v_{\mathrm{num}}$ for the linear
(orange) and finite-amplitude (green) approximations. Each trial
contributes one point for each approximation. The dashed diagonal
indicates perfect agreement, $v_{\mathrm{theory}}=v_{\mathrm{num}}$.
(b) Relative velocity error of the finite-amplitude approximation,
$|v_{\mathrm{NL}}-v_{\mathrm{num}}|/|v_{\mathrm{num}}|$, versus the
RMS spatial variation $G_{\mathrm{rms}}$ [Eq.~\eqref{eq:spatial_variation}].
Spatial and temporal averages in $G_{\mathrm{rms}}$ are taken over all
sites and the 11 snapshots in the classification window.
}
\label{fig:defect_velocity}
\end{figure*}

To evaluate Eq.~\eqref{eq:centroid_velocity} for numerical profiles without prescribing their shape, we approximate the integrals by lattice sums. With $u_i(t)=\vartheta_i(t)-Q_{\mathrm{bg}}$, the finite-amplitude velocity prediction is
\begin{equation}\label{eq:finite_velocity}
 v_{\mathrm{NL}}=\left\langle
 \frac{\sum_i[\mathcal{F}(Q_{\mathrm{bg}}+u_i)-\mathcal{F}(Q_{\mathrm{bg}})]}{\sum_i u_i}
 \right\rangle_t,
\end{equation}
where $Q_{\mathrm{bg}}$ is a time-independent estimate of the background gradient, and $\langle\cdot\rangle_t$ denotes the mean over the observation window. This expression applies to profiles of arbitrary shape for which the centroid approximation is valid and the integrated deviation is nonzero.

\subsection{Comparison with numerical simulations}

We compare Eqs.~\eqref{eq:linear_velocity} and
\eqref{eq:finite_velocity} with the numerical velocities of all
4016 trials classified as defect states for $\mu=1$
[Fig.~\ref{fig:defect_velocity}].
The background gradient $Q_{\mathrm{bg}}$ is estimated by a flatness-weighted kernel density method, and $v_{\mathrm{num}}$ is measured from spatial Fourier-mode phases during short-time reintegration (Sec.~S5).

Figure~\ref{fig:defect_velocity}(a) compares the theoretical
predictions with the numerical velocities.
The linear predictions deviate substantially from the diagonal,
with many points in the second and fourth quadrants, indicating
incorrect predictions of the propagation direction.
In contrast, the finite-amplitude predictions closely follow
the diagonal for both positive and negative velocities.
The mean relative errors are 1.133 and 0.00884 for the linear
and finite-amplitude approximations, respectively, with a
maximum error of 0.0781 for the latter.
While the linear approximation predicts the wrong propagation
direction in 2077 trials, the finite-amplitude approximation
predicts the correct direction in all 4016 trials.
These results demonstrate that the finite-amplitude theory accurately describes the propagation of observed defects without a prescribed profile. We also evaluate the predictions for all 430 defect states in the H5 ensemble of Fig.~\ref{fig:collective_selection}(b). The linear theory gives the wrong direction for all 430, whereas the finite-amplitude predictions have the correct direction in every case, with a mean relative error of 0.739\% (Sec.~S7 and Fig.~S6). Even the H1 finite-amplitude flux evaluated on these same H5 profiles gives a mean error of 0.608\%. This comparison concerns velocity prediction given the profile, not the sensitivity of the profile or state selection to higher harmonics.

\subsection{Validity of the local flux approximation}
\label{subsec:local_flux_validity}

The local flux approximation underlying
Eq.~\eqref{eq:centroid_velocity} assumes that the phase
gradient varies slowly in space.
To quantify the departure from this assumption, we define
the root-mean-square spatial variation of the phase gradient,
\begin{equation}\label{eq:spatial_variation}
 G_{\mathrm{rms}}
 =\sqrt{\langle(\vartheta_{i+1}-\vartheta_i)^2\rangle_{i,t}},
\end{equation}
where $\langle\cdot\rangle_{i,t}$ denotes averaging over
all lattice sites and the observation window.
Figure~\ref{fig:defect_velocity}(b) shows that the relative
velocity error remains below 0.08 even when $G_{\mathrm{rms}}$
approaches 1 rad, where the phase gradient can no longer
generally be regarded as slowly varying on the lattice scale.

The accuracy of the velocity prediction can be understood
in part by considering the spatial sum of the discrete flux.
For nearest-neighbor interactions, the exact discrete flux is
\begin{equation}
 F_i^{(1)}=-K_0[g_H(\vartheta_i)+g_H(-\vartheta_{i-1})],
\end{equation}
whereas its local approximation is
$\mathcal{F}^{(1)}(\vartheta_i)=-2K_0\sum_n c_n\cos(n\vartheta_i)$.
Although these expressions generally differ at individual sites, periodic boundary conditions give
\begin{align}
 \sum_i F_i^{(1)}
 &=-2K_0\sum_{i,n} c_n\cos(n\vartheta_i)\notag\\
 &=\sum_i\mathcal{F}^{(1)}(\vartheta_i).
 \label{eq:nearest_neighbor_cancellation}
\end{align}
Thus the nearest-neighbor local flux errors cancel exactly in the spatial sum, for arbitrary spatial variations of $\vartheta_i$ and any periodic coupling function.

Since the centroid velocity is governed by the spatially
integrated excess flux, this cancellation is directly
relevant to the accuracy of the velocity formula.
The dominance of nearest-neighbor interactions in the
inverse-cubic coupling helps explain why the velocity
prediction remains accurate even for sharply varying
profiles, although the cancellation is not generally exact
for longer-range interactions.
A quantitative comparison between the local flux error and
the error remaining after spatial averaging is presented
in Sec.~S6 and Fig.~S4 of the supplementary material.

\section{Discussion and conclusions}\label{sec:discussion}

We have studied a mechanically motivated ring of oscillators with inverse-cubic coupling. Increasing the Rayleigh nonlinearity over the range studied promotes finite-time local phase alignment at fixed coupling amplitude. At $\mu=1$, higher harmonics preserve similar late-time fractions of the three broad collective states yet substantially change their winding-number selection toward in-phase synchronization. Linear stability alone cannot account for this difference.

Our central dynamical result is a finite-amplitude velocity formula based on the conservation of the phase gradient. It determines both the magnitude and direction of the velocity from an observed defect profile, without assuming its shape. The agreement remains accurate for sharply varying gradients and when higher harmonics are included. The exact cancellation of nearest-neighbor flux errors in the spatial sum applies to any periodic coupling function and helps explain this robustness.

The theory does not determine the formation, shape, or stability of defects. Some defects persist over the observation interval, whereas others disappear during relaxation to twisted states. The asymptotic fate of the irregular states remains unresolved. The present higher-harmonic simulations test $\mu=1$, not the entire range of nonlinearities or the strong-nonlinearity regime where the first-harmonic approximation may even give the wrong sign of the pairwise locking slope. The model neglects the near-field details, curved-substrate elasticity, viscoelasticity, cellular heterogeneity, and noise. Relating the observation times to embryonic development would require an independent estimate of the nearest-neighbor coupling strength in the myocardium.

\section*{Supplementary Material}
See the supplementary material for details of the
model, numerical methods, state classification,
stability analysis, winding-number selection,
defect propagation, and higher-harmonic effects.

\begin{acknowledgments}
We thank Tianjing Zhou for helpful discussions. This work was supported by JSPS KAKENHI Grant Number JP24K06895 to N.U.
\end{acknowledgments}

\section*{Author declarations}
\subsection*{Conflict of interest}
The authors have no conflicts to disclose.

\subsection*{Author contributions}
\textbf{Akinari Tomiie:} 
Conceptualization; Formal analysis;
Investigation; Software; Visualization;
Writing -- original draft;
Writing -- review \& editing.

\textbf{Nariya Uchida:} Conceptualization;
Formal analysis; Funding acquisition;
Supervision; Validation;
Writing -- review \& editing.

\section*{Data Availability}

The data and codes that support the findings of this study
are openly available in Zenodo at
\url{https://doi.org/10.5281/zenodo.25673850} \cite{TomiieZenodo2026}.

\bibliography{tomiie2027collective}

@article{Nitsan2016,
  author = {Nitsan, Ido and Drori, Stavit and Lewis, Yair E. and Cohen, Shlomi and Tzlil, Shelly},
  title = {Mechanical communication in cardiac cell synchronized beating},
  journal = {Nat. Phys.},
  volume = {12},
  pages = {472--477},
  year = {2016},
  doi = {10.1038/nphys3619}
}

@article{CohenSafran2016,
  author = {Cohen, Ohad and Safran, Samuel A.},
  title = {Elastic interactions synchronize beating in cardiomyocytes},
  journal = {Soft Matter},
  volume = {12},
  pages = {6088--6095},
  year = {2016},
  doi = {10.1039/C6SM00351F}
}

@article{TomiieUchida2026,
  author = {Tomiie, Akinari and Uchida, Nariya},
  title = {Dynamical Theory of Elastic Synchronization of Cardiomyocytes},
  journal = {J. Phys. Soc. Jpn.},
  volume = {95},
  pages = {073001},
  year = {2026},
  doi = {10.7566/JPSJ.95.073001}
}

@article{Chiou2016,
  author = {Chiou, Kevin K. and others},
  title = {Mechanical signaling coordinates the embryonic heartbeat},
  journal = {Proc. Natl. Acad. Sci. U.S.A.},
  volume = {113},
  pages = {8939--8944},
  year = {2016},
  doi = {10.1073/pnas.1520428113}
}

@article{WolfrumOmelchenko2011,
  author = {Wolfrum, Matthias and Omel'chenko, Oleh E.},
  title = {Chimera states are chaotic transients},
  journal = {Phys. Rev. E},
  volume = {84},
  pages = {015201},
  year = {2011},
  doi = {10.1103/PhysRevE.84.015201}
}

@article{Bers2002,
  author = {Bers, Donald M.},
  title = {Cardiac excitation--contraction coupling},
  journal = {Nature},
  volume = {415},
  pages = {198--205},
  year = {2002},
  doi = {10.1038/415198a}
}

@article{Tang2011,
  author = {Tang, Xin and Bajaj, Piyush and Bashir, Rashid and Saif, Taher A.},
  title = {How far cardiac cells can see each other mechanically},
  journal = {Soft Matter},
  volume = {7},
  pages = {6151--6158},
  year = {2011},
  doi = {10.1039/C0SM01453B}
}

@article{Martinsen2005,
  author = {Martinsen, Brad J.},
  title = {Reference guide to the stages of chick heart embryology},
  journal = {Dev. Dyn.},
  volume = {233},
  pages = {1217--1237},
  year = {2005},
  doi = {10.1002/dvdy.20468}
}

@article{Nerurkar2006,
  author = {Nerurkar, Nandan L. and Ramasubramanian, Ashok and Taber, Larry A.},
  title = {Morphogenetic adaptation of the looping embryonic heart to altered mechanical loads},
  journal = {Dev. Dyn.},
  volume = {235},
  pages = {1822--1829},
  year = {2006},
  doi = {10.1002/dvdy.20813}
}

@article{MannerYelbuz2019,
  author = {M{\"a}nner, J{\"o}rg and Yelbuz, Talat Mesud},
  title = {Functional Morphology of the Cardiac Jelly in the Tubular Heart of Vertebrate Embryos},
  journal = {J. Cardiovasc. Dev. Dis.},
  volume = {6},
  number = {1},
  pages = {12},
  year = {2019},
  doi = {10.3390/jcdd6010012}
}

@article{Duguet2019,
  author = {Duguet, Yohann and Maistrenko, Yuri L.},
  title = {Loss of coherence among coupled oscillators:
           From defect states to phase turbulence},
  journal = {Chaos},
  volume = {29},
  pages = {121103},
  year = {2019},
  doi = {10.1063/1.5125119}
}

@article{Zhou2026,
  author = {Zhou, Tianjing and Uchida, Nariya},
  title = {Defect states as a precursor of the chimera states
           in a ring of non-locally coupled oscillators},
  journal = {arXiv preprint arXiv:2602.10533},
  year = {2026},
  doi = {10.48550/arXiv.2602.10533}
}

@article{haraguchi2006,
  author  = {Haraguchi, Y. and Shimizu, T. and Yamato, M. and Kikuchi, A. and Okano, T.},
  title   = {Electrical coupling of cardiomyocyte sheets occurs rapidly via functional gap junction formation},
  journal = {Biomaterials},
  year    = {2006},
  volume  = {27},
  number  = {27},
  pages   = {4765--4774}
}

@article{KawaseUchida2019,
  author  = {Kawase, K. and Uchida, N.},
  title   = {Critical Behavior at the Onset of Multichimera States in a Coupled-Oscillator Array},
  journal = {arXiv preprint arXiv:1907.07285},
  year    = {2019},
  doi     = {10.48550/arXiv.1907.07285}
}

@article{LeeKimPark2024,
  author  = {Lee, H. S. and Kim, B. J. and Park, H. J.},
  title   = {Stability of twisted states in power-law-coupled {Kuramoto} oscillators on a circle with and without time delay},
  journal = {Phys. Rev. E},
  year    = {2024},
  volume  = {109},
  number  = {6},
  pages   = {064203},
  doi     = {10.1103/PhysRevE.109.064203}
}

@article{Horning2012,
  author = {H{\"o}rning, Marcel and Kidoaki, Satoru
            and Kawano, Takahito and Yoshikawa, Kenichi},
  title = {Rigidity matching between cells and the
           extracellular matrix leads to the
           stabilization of cardiac conduction},
  journal = {Biophys. J.},
  volume = {102},
  pages = {379--387},
  year = {2012},
  doi = {10.1016/j.bpj.2011.12.018}
}

@article{SakaguchiKuramoto1986,
  author = {Sakaguchi, Hidetsugu and Kuramoto, Yoshiki},
  title = {A soluble active rotator model showing
           phase transitions via mutual entrainment},
  journal = {Prog. Theor. Phys.},
  volume = {76},
  pages = {576--581},
  year = {1986},
  doi = {10.1143/PTP.76.576}
}

@article{AhnertPikovsky2008,
  author = {Ahnert, Karsten and Pikovsky, Arkady},
  title = {Traveling waves and compactons in phase
           oscillator lattices},
  journal = {Chaos},
  volume = {18},
  pages = {037118},
  year = {2008},
  doi = {10.1063/1.2955758}
}

@article{RosenauPikovsky2020,
  author = {Rosenau, Philip and Pikovsky, Arkady},
  title = {Solitary phase waves in a chain of
           autonomous oscillators},
  journal = {Chaos},
  volume = {30},
  pages = {053119},
  year = {2020},
  doi = {10.1063/1.5144939}
}

@article{Shi2014,
  author = {Shi, Yunfei and Yao, Jiang and Xu, Gang
            and Taber, Larry A.},
  title = {Bending of the looping heart:
           Differential growth revisited},
  journal = {J. Biomech. Eng.},
  volume = {136},
  pages = {081002},
  year = {2014},
  doi = {10.1115/1.4026645}
}

@article{Filas2011,
  author = {Filas, Benjamen A. and Bayly, Philip V.
            and Taber, Larry A.},
  title = {Mechanical stress as a regulator of
           cytoskeletal contractility and nuclear
           shape in embryonic epithelia},
  journal = {Ann. Biomed. Eng.},
  volume = {39},
  pages = {443--454},
  year = {2011},
  doi = {10.1007/s10439-010-0171-7}
}

@misc{TomiieZenodo2026,
  author = {Tomiie, Akinari and Uchida, Nariya},
  title  = {Data and code for ``Collective dynamics of
            cardiomyocytes as a mechanically coupled
            oscillator ring''},
  year   = {2026},
  publisher = {Zenodo},
  version = {1.0},
  doi    = {10.5281/zenodo.25673850}
}

@article{SteinLutherParlitz2017,
  author = {Stein, Sebastian and Luther, Stefan and Parlitz, Ulrich},
  title = {Impact of viscoelastic coupling on the synchronization of
           symmetric and asymmetric self-sustained oscillators},
  journal = {New J. Phys.},
  volume = {19},
  pages = {063040},
  year = {2017},
  doi = {10.1088/1367-2630/aa6d4a}
}

@article{SpreckelsenLutherParlitz2019,
  author = {Spreckelsen, Florian and Luther, Stefan and Parlitz, Ulrich},
  title = {Synchronization of viscoelastically coupled excitable oscillators},
  journal = {Phys. Rev. E},
  volume = {100},
  pages = {032214},
  year = {2019},
  doi = {10.1103/PhysRevE.100.032214}
}

@article{Pikovsky2026,
  author = {Pikovsky, Arkady},
  title = {Conservative dynamics in phase oscillator networks},
  journal = {J. Phys. Complex.},
  volume = {7},
  pages = {025008},
  year = {2026},
  doi = {10.1088/2632-072X/ae669b}
}

@article{Morimura2026,
  author = {Morimura, Hiroyuki},
  title = {Self-amplifying synchronization in oscillator networks
           with state-dependent elastic coupling},
  journal = {Phys. Scr.},
  volume = {101},
  pages = {295007},
  year = {2026},
  doi = {10.1088/1402-4896/ae895b}
}
\end{document}